\documentclass[aps,pra,reprint,superscriptaddress,longbibliography,showkeys,floatfix]{revtex4-2}
\usepackage{amsmath,amssymb}
\usepackage{graphicx}
\usepackage{physics}
\usepackage[hidelinks]{hyperref}
\begin{document}

\title{Non-equilibrium quantum thermometry driven by classical stochastic noise and coherence control}

\author{Taysa M. Mendon\c{c}a}
\email{taysa.mendesdemendonca@ucd.ie}
\affiliation{Instituto de F\'isica de S\~ao Carlos, Universidade de S\~ao Paulo, CP 369, 13560-970 S\~ao Carlos, SP, Brazil}
\affiliation{School of Physics, University College Dublin, Belfield Dublin 4, Ireland}
\affiliation{Centre for Quantum Engineering, Science, and Technology, University College Dublin, Belfield, Dublin 4, Ireland}

\author{Diogo L. Barreto}
\email{diogolbar@gmail.com}
\affiliation{Instituto de F\'isica de S\~ao Carlos, Universidade de S\~ao Paulo, CP 369, 13560-970 S\~ao Carlos, SP, Brazil}

\author{Diogo O. Soares-Pinto}
\email{dosp@ifsc.usp.br}
\affiliation{Instituto de F\'isica de S\~ao Carlos, Universidade de S\~ao Paulo, CP 369, 13560-970 S\~ao Carlos, SP, Brazil}

\author{Lucas C. C\'eleri\href{https://orcid.org/0000-0001-5120-8176}{\includegraphics[scale=0.05]{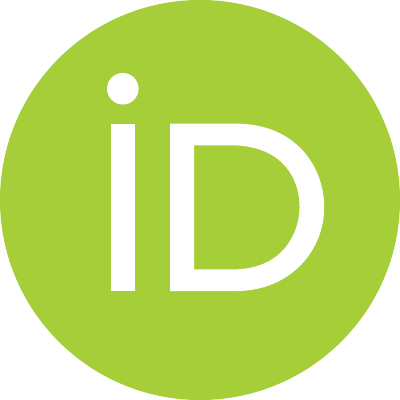}}}
\email{lucas@qpequi.com}
\affiliation{Instituto de F\'isica de S\~ao Carlos, Universidade de S\~ao Paulo, CP 369, 13560-970 S\~ao Carlos, SP, Brazil}
\affiliation{QPequi Group, Institute of Physics, Federal University of Goi\'as, Goi\^ania, Goi\'as, 74.690-900, Brazil}

\begin{abstract}
A qubit coupled to a thermal reservoir can encode information about the reservoir temperature before reaching equilibrium. We examine how two external controls affect this transient response: a classical stochastic pump and a periodic modulation of the qubit transition frequency. We compare the temperature quantum Fisher information with the Fisher information accessible through an energy measurement. At the lower temperature studied, exponentially and Gaussian-correlated pumps produce pronounced transient peaks. For the Gaussian correlation function, the calculated stationary state remains close to the reservoir Gibbs state despite the large transient response. For frequency modulation, we derive a microscopic time-local master equation and the corresponding temperature sensitivities, including the phase contribution of the Lamb shift. For probes prepared in an energy eigenstate, energy measurements attain the quantum Fisher information throughout the evolution.
\end{abstract}

\maketitle

\section{Introduction}

Quantum thermometry relies on the dependence of the state of a quantum probe on the temperature of its environment. At thermal equilibrium, this dependence is determined by the Gibbs distribution, and energy measurements attain the optimal precision bound. Away from equilibrium, however, temperature information can be encoded not only in the populations of the energy eigenstates but also in the magnitude and phase of quantum coherences. The thermometric sensitivity then depends on the initial preparation, the probe-reservoir interaction, and the time at which the probe is measured. These properties can be characterized by the quantum Fisher information (QFI), obtained by maximizing the classical Fisher information over all possible measurements on the probe~\cite{Fisher1925,Braunstein1994,Giovannetti2006,Giovannetti2011}.

The possibility of exploiting nonequilibrium dynamics for quantum thermometry has been investigated both theoretically and experimentally. Single-qubit thermometric protocols have been simulated using linear optics~\cite{Mancino}, while the relationship between thermometric precision, energy fluctuations, and quantum coherence has been explored in the context of thermal relaxation~\cite{cavina,Frazao}. In particular, the transient QFI can exceed its equilibrium value even in the absence of external control. Dynamical approaches to temperature inference have also been investigated~\cite{Xie}. These results establish the relevance of finite-time dynamics to quantum thermometry without requiring the probe itself to be in thermal equilibrium.

The thermometric response also depends on the physical properties of the probe-reservoir interaction. Non-Markovian dynamics~\cite{Aiache24}, noncommuting interaction Hamiltonians~\cite{Aiache25}, and strong probe-reservoir coupling~\cite{Tan} can substantially modify the temperature dependence of the reduced state. However, neither the preservation of quantum coherence nor the occurrence of non-Markovian effects necessarily implies an enhancement of thermometric sensitivity. Such an enhancement depends on how the dynamics modifies the distinguishability of probe states associated with different reservoir temperatures.

In this work, we investigate two distinct mechanisms for externally controlling the thermometric response of a two-level quantum probe. The first consists of driving the probe with a classical stochastic field whose temporal correlations modify the excitation and relaxation rates~\cite{CostaFilho2017}. The second consists of periodically modulating the transition frequency of the probe, thereby modifying its interaction with the thermal reservoir~\cite{Celeri2008,Diogo2011,Mukherjee2019}. Although the external controls are independent of the reservoir temperature, they modify the dynamical process through which temperature information is encoded in the probe.

For classical stochastic pumping, we establish an upper bound on the stationary QFI and show that substantial thermometric enhancements can nevertheless occur during the transient dynamics. We relate these enhancements to the temperature dependence of the probe populations and the reduction of their variance and discuss the limitations imposed by the complete positivity of the effective dynamics. For frequency modulation, we derive a microscopic time-local master equation that retains finite-time reservoir correlations. This formulation allows us to distinguish the temperature information encoded through dissipative processes from that encoded in the phase of quantum coherences. Our numerical results illustrate that external control can substantially modify the thermometric response without necessarily enhancing its maximum sensitivity.

Throughout the analysis, we compare the QFI with the classical Fisher information associated with energy measurements. This comparison allows us to identify the temperature information accessible through population measurements and to characterize the additional information encoded in quantum coherences.

We adopt units in which $\hbar=k_B=1$.

\section{Thermometric framework and control protocols}
\label{sec:model}

We consider a two-level probe $P$ (qubit) coupled to a bosonic thermal reservoir $E$ at an unknown temperature $T$. We investigate whether external control can improve the thermometric sensitivity of the probe or modify its optimal interaction time. Two independent protocols are considered: a classical stochastic field inducing transitions between the energy eigenstates and a deterministic modulation of the transition frequency. 

\subsection{Thermometric framework}
\label{subsec:thermometric-framework}

The free Hamiltonian of the uncontrolled probe is $H_P=(\omega_0/2)\sigma_z$, with $\omega_0>0$. We write its reduced state as $\rho_t=(\mathbb I+\vec n(t)\cdot\vec\sigma)/2$, where $\vec\sigma$ is the vector of Pauli matrices and $\vec n(0)=r(0)(\sin\theta_0\cos\phi_0,\sin\theta_0\sin\phi_0,\cos\theta_0)$, with $0\leq r(0)\leq1$. The initial preparation is independent of $T$. In the numerical analysis below we consider pure states, $r(0)=1$. Owing to the rotational symmetry of both dynamical models about the $z$ axis, the QFI is independent of $\phi_0$, which we set to zero without loss of generality.

Within the Born-Markov description, the thermal excitation and relaxation rates are $\gamma_\uparrow=\gamma N(\omega_0)$ and $\gamma_\downarrow=\gamma[N(\omega_0)+1]$, where $N(\omega_0)=(e^{\omega_0/T}-1)^{-1}$ and $\gamma$ is a temperature-independent decay coefficient. In the interaction picture, neglecting the Lamb shift, the uncontrolled dynamics is given by~\cite{cavina}
\begin{align}
    n_1(t)&=e^{-D_0(t)/2}r(0)\sin\theta_0\cos\phi_0, \label{eq:bloch-n1}\\
    n_2(t)&=e^{-D_0(t)/2}r(0)\sin\theta_0\sin\phi_0, \label{eq:bloch-n2}\\
    n_3(t)&=e^{-D_0(t)}r(0)\cos\theta_0\notag\\ &\quad-[1-e^{-D_0(t)}]\tanh\!\left(\frac{\omega_0}{2T}\right), \label{eq:bloch-n3}
\end{align}
where $D_0(t)=\gamma[2N(\omega_0)+1]t$. The asymptotic state is $\rho_{\rm Gibbs}=e^{-H_P/T}/\operatorname{Tr}(e^{-H_P/T})$. These dynamics provide the reference for the stochastic-pumping protocol. For frequency modulation, the corresponding reference will be obtained from the same microscopic model with the modulation switched off.

The quantum Fisher information (QFI) associated with the temperature, $Q_T$, characterizes the maximum classical Fisher information attainable through measurements on the probe. For a full-rank qubit state,
\begin{equation}
    Q_T=|\partial_T\vec n(t)|^2+\frac{[\vec n(t)\cdot\partial_T\vec n(t)]^2}{1-|\vec n(t)|^2}.
    \label{fishtrab}
\end{equation}
Temperature derivatives are taken at fixed interaction times, initial preparation, and microscopic as well as external control parameters. Since the initial state is independent of the reservoir temperature, $Q_T(0)=0$.

For a nondegenerate Hamiltonian proportional to $\sigma_z$, energy measurements yield probabilities $p_\pm(t)=[1\pm n_3(t)]/2$. Their classical Fisher information is
\begin{equation}
  \begin{aligned}
    Q_L&=\sum_{\alpha=\pm}\frac{[\partial_Tp_\alpha(t)]^2}{p_\alpha(t)}\\
    &=\frac{[\partial_T n_3(t)]^2}{1-n_3^2(t)}\leq Q_T,
  \end{aligned}
  \label{limfisher}
\end{equation}
where the quotient assumes nonzero outcome probabilities. Both protocols preserve diagonal initial states (with respect to the energy eigenbasis), for which $Q_T=Q_L$. For coherent preparations, energy measurements need not exhaust the available temperature information. The precision of a locally unbiased estimator $\hat T$, obtained from $\nu$ independently and identically prepared probes measured in the same way, is bounded by
\begin{equation}
    \operatorname{Var}(\hat T)\geq\frac{1}{\nu\mathcal F_C}\geq\frac{1}{\nu Q_T},
    \label{eq:cramer-rao}
\end{equation}
where $\mathcal F_C=Q_L$ for energy measurements.

\subsection{Classical stochastic pumping}
\label{subsec:stochastic-pumping}

The classical field provides an additional mechanism for inducing transitions between the energy eigenstates. Its temporal correlations can modify the dissipative dynamics without changing the reservoir itself~\cite{CostaFilho2017}. The field statistics are calibrated and independent of $T$, while the pump modifies the encoding of temperature information but is not an independent source of it.

Following Ref.~\cite{CostaFilho2017}, we treat the probe-reservoir interaction within the Born-Markov approximation and the stochastic interaction perturbatively, retaining its temporal correlations. Tracing out the reservoir and averaging over the stochastic realizations yields, in the interaction picture and neglecting frequency shifts,
\begin{equation}
  \begin{aligned}
    \frac{d\rho_t}{dt}&=\mathcal L_P(\rho_t)\\
    &=\gamma_1(t)\mathcal D[\sigma_+]\rho_t+\gamma_2(t)\mathcal D[\sigma_-]\rho_t,
  \end{aligned}
  \label{evolu}
\end{equation}
where $\mathcal D[L]\rho=L\rho L^\dagger-\{L^\dagger L,\rho\}/2$ and $\sigma_\pm$ are the raising and lowering operators. The excitation and relaxation rates are
\begin{equation}
  \begin{aligned}
    \gamma_1(t)&=\gamma N(\omega_0)+\eta(t),\\
    \gamma_2(t)&=\gamma[N(\omega_0)+1]+\eta(t).
  \end{aligned}
\end{equation}
Unlike the thermal reservoir, the stochastic field contributes equally to both rates, so that $\gamma_2(t)-\gamma_1(t)=\gamma$. For the stationary, zero-mean stochastic field with a real autocorrelation function $\mathcal S(\tau)$ considered here,
\begin{equation}
    \eta(t)=2\int_0^t d\tau\,\mathcal S(\tau)\cos(\Delta\omega_0\tau),
    \label{eq:decaying-rate}
\end{equation}
where $\Delta\omega_0$ is the detuning between the characteristic frequency of the field and the bare transition frequency. Depending on the temporal correlations of the stochastic field, $\eta(t)$ may become sufficiently negative to render $\gamma_1(t)<0$, leading to a breakdown of CP-divisibility. The complete positivity of the resulting dynamical map must, however, be verified independently. The unpumped dynamics is recovered for $\eta(t)=0$.

\subsection{Frequency modulation}
\label{subsec:frequency-modulation}

In the second protocol, a deterministic external field periodically modulates the transition frequency of the probe~\cite{Celeri2008}. The Hamiltonian is
\begin{equation}
  \begin{aligned}
    H_P(t)&=\frac{\omega_L(t)}{2}\sigma_z,\\
    \omega_L(t)&=\omega_0+\chi\sin(\zeta t),
  \end{aligned}
  \label{eq:modulated-hamiltonian}
\end{equation}
where $\chi$ and $\zeta>0$ denote the modulation amplitude and angular frequency, respectively, and $\abs{\chi}<\omega_0$ ensures a positive instantaneous gap. Since $[H_P(t),H_P(s)]=0$, the modulation does not induce transitions in an isolated probe. Instead, it modifies the interaction with the reservoir through the free propagator. The microscopic dynamics and its temperature dependence are derived in Sec.~\ref{sec:frequency_modulation}.

\section{Quantum thermometry under classical stochastic pumping}
\label{sec:classical-noise}

From Eq.~\eqref{evolu}, the Bloch equations are $\dot n_j=-\Gamma_{\mathrm{noise}}(t)n_j/2$ ($j=1,2$) and $\dot n_3=-\Gamma_{\mathrm{noise}}(t)n_3-\gamma$, where $\Gamma_{\mathrm{noise}}(t)=\gamma[2N(\omega_0)+1]+2\eta(t)$. Defining $K_{\mathrm{noise}}(t)=\int_0^t ds\,\Gamma_{\mathrm{noise}}(s)$, their solution is
\begin{align}
    n_{1,2}(t)&=e^{-K_{\mathrm{noise}}(t)/2}n_{1,2}(0), \label{eq:noise-transverse}\\
    n_3(t)&=e^{-K_{\mathrm{noise}}(t)}n_3(0)\notag\\ &\quad-\gamma\int_0^t ds\,e^{-[K_{\mathrm{noise}}(t)-K_{\mathrm{noise}}(s)]}. \label{eq:noise-n3}
\end{align}
The temperature sensitivities entering Eq.~\eqref{fishtrab} are obtained by differentiating the Bloch equations with respect to $T$, using $\partial_T\Gamma_{\mathrm{noise}}=2\gamma\partial_T N(\omega_0)$ and $\partial_T n_j(0)=0$, and integrating the resulting linear equations simultaneously with the state dynamics. The derivative of the Bose occupation is $\partial_T N(\omega_0)=(\omega_0/T^2)N(\omega_0)[N(\omega_0)+1]$.

For diagonal preparations, $p_e(t)=[1+n_3(t)]/2$ and the QFI reduces to
\begin{equation}
    Q_T(t)=Q_L(t)=\frac{[\partial_Tp_e(t)]^2}{p_e(t)[1-p_e(t)]}.
    \label{eq:noise-population-qfi}
\end{equation}
Thus, the pump may enhance thermometric sensitivity by increasing the population derivative or reducing the variance of the energy measurement outcomes (in units of the squared gap), or both. A revival of purity alone is not sufficient to establish a thermometric advantage.

If $\eta(t)\to\eta_\infty$ and the asymptotic longitudinal relaxation rate is strictly positive, the stationary state is diagonal with excited-state population
\begin{equation}
  \begin{aligned}
    \rho_{11}^{\rm ss}&=\frac{\gamma N(\omega_0)+\eta_\infty}{\gamma[2N(\omega_0)+1]+2\eta_\infty}\\
    &=\frac{m}{2m+1},\\
    m&=N(\omega_0)+\frac{\eta_\infty}{\gamma}.
  \end{aligned}
  \label{eq:stationary-population}
\end{equation}
Since $\eta_\infty$ is independent of temperature, Eq.~\eqref{eq:noise-population-qfi} gives
\begin{equation}
    Q_T^{\rm ss}=\frac{[\partial_T N(\omega_0)]^2}{m(m+1)(2m+1)^2}.
    \label{eq:stationary-qfi}
\end{equation}
For $T>0$ and $\eta_\infty\geq0$, the denominator increases monotonically with $m\geq N(\omega_0)$, while the numerator is unaffected by the pump. Hence
\begin{equation}
  \begin{aligned}
    Q_T^{\rm ss}&\leq Q_T^{\rm Gibbs},\\
    Q_T^{\rm Gibbs}&=\frac{\omega_0^2}{4T^4}\operatorname{sech}^2\!\left(\frac{\omega_0}{2T}\right),
  \end{aligned}
  \label{eq:stationary-qfi-bound}
\end{equation}
with equality for $\eta_\infty=0$. Both correlation functions considered below satisfy $\eta_\infty\geq0$. Any enhancement beyond the Gibbs benchmark must, therefore, be transient.

The map in Eqs.~\eqref{eq:noise-transverse} and \eqref{eq:noise-n3} has the affine form $n_{1,2}(t)=\sqrt{a(t)}n_{1,2}(0)$ and $n_3(t)=a(t)n_3(0)+c(t)$, with $a(t)=e^{-K_{\mathrm{noise}}(t)}$ and $c(t)$ given by Eq.~\eqref{eq:noise-n3} evaluated at $n_3(0)=0$. Positivity of the corresponding Choi matrix gives the necessary and sufficient conditions for complete positivity,
\begin{equation}
    0\leq a(t)\leq1,\qquad |c(t)|\leq1-a(t).
    \label{eq:noise-cp-condition}
\end{equation}
Negative instantaneous rates imply CP-indivisibility for these invertible maps~\cite{RHP2012}, but do not necessarily violate Eq.~\eqref{eq:noise-cp-condition}. We numerically verify the latter over the considered interaction interval.

For exponential (Ornstein--Uhlenbeck) and Gaussian temporal correlations, the respective autocorrelation functions at positive lag are~\cite{CostaFilho2017}
\begin{align}
    \mathcal S_{\rm exp}(\tau)&=\frac{\Omega}{2\tau_c}e^{-\tau/\tau_c}, \label{eq:exponential-correlation}\\
    \mathcal S_{\rm Gauss}(\tau)&=\frac{\Omega}{\tau_c\sqrt\pi}e^{-(\tau/\tau_c)^2}, \label{eq:gaussian-correlation}
\end{align}
where $\tau_c$ is the characteristic correlation time and $\Omega=2\int_0^\infty d\tau\,\mathcal S(\tau)$ is the integrated noise strength. Substitution into Eq.~\eqref{eq:decaying-rate} gives, respectively, $\eta_\infty=\Omega/[1+(\Delta\omega_0\tau_c)^2]$ and $\eta_\infty=\Omega e^{-(\Delta\omega_0\tau_c)^2/4}$. The finite-time coefficients are evaluated from the same integral.

Following Ref.~\cite{CostaFilho2017}, we fix $\Delta\omega_0\tau_c=8.5$, which approximately minimizes the exponential pump contribution over time and detuning-correlation-time products at fixed $\Omega$. All numerical frequencies and rates are expressed in units of $\omega_0$ and times in units of $\omega_0^{-1}$. We choose $\Delta\omega_0/\omega_0=1$, $\omega_0\tau_c=8.5$, and $\gamma/\omega_0=1$. The noise strengths $\Omega/\omega_0=0.91$ (exponential) and $0.47$ (Gaussian) are adopted from the same reference. They lie near the onset of negative excitation rates at the reference occupation $N(\omega_0)=0.05$: setting $\min_t\gamma_1(t)=0$ gives $\Omega_{\rm crit}/\omega_0\simeq0.9433$ and $0.5070$, respectively, for our correlation functions.

\subsection{Exponential temporal correlations}
\label{subsec:exponential-correlations}

\begin{figure*}[t]
    \centering
    \includegraphics[width=0.46\textwidth,height=0.29\textheight,keepaspectratio]{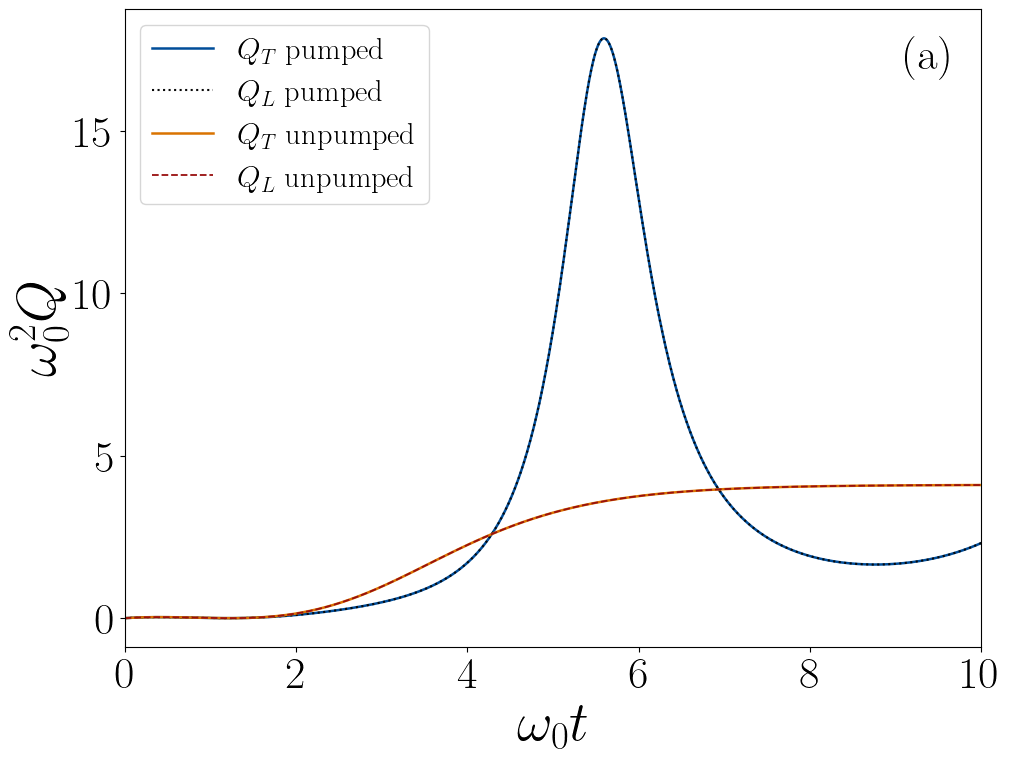}\hfill
    \includegraphics[width=0.46\textwidth,height=0.29\textheight,keepaspectratio]{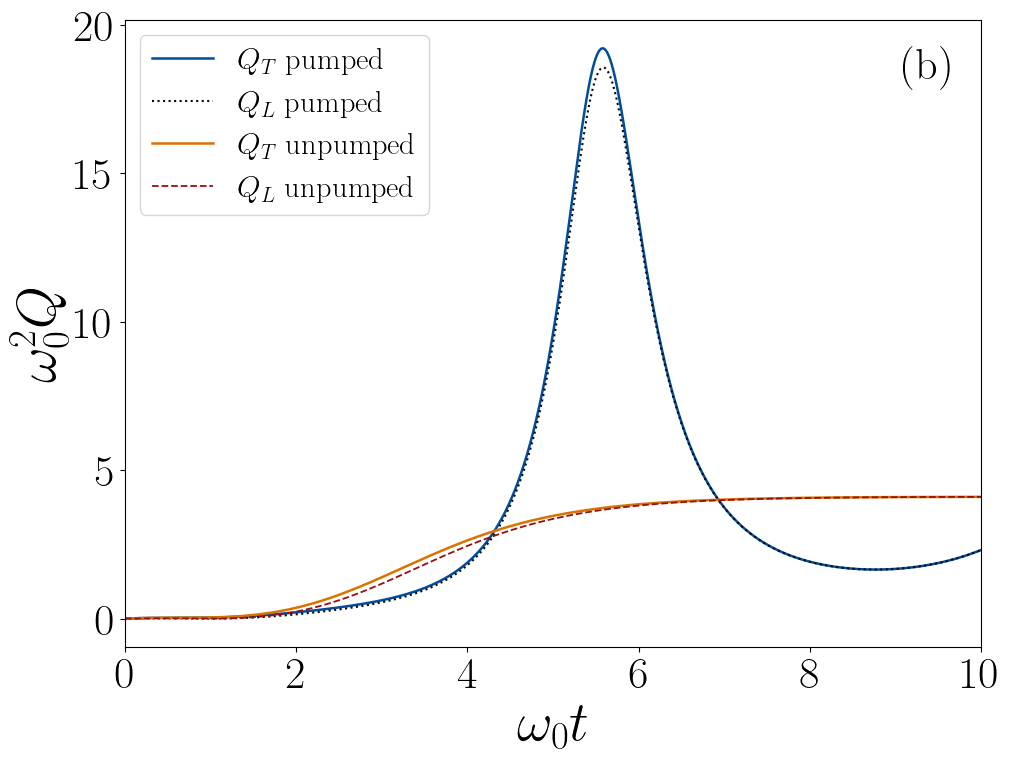}\\[2pt]
    \includegraphics[width=0.46\textwidth,height=0.29\textheight,keepaspectratio]{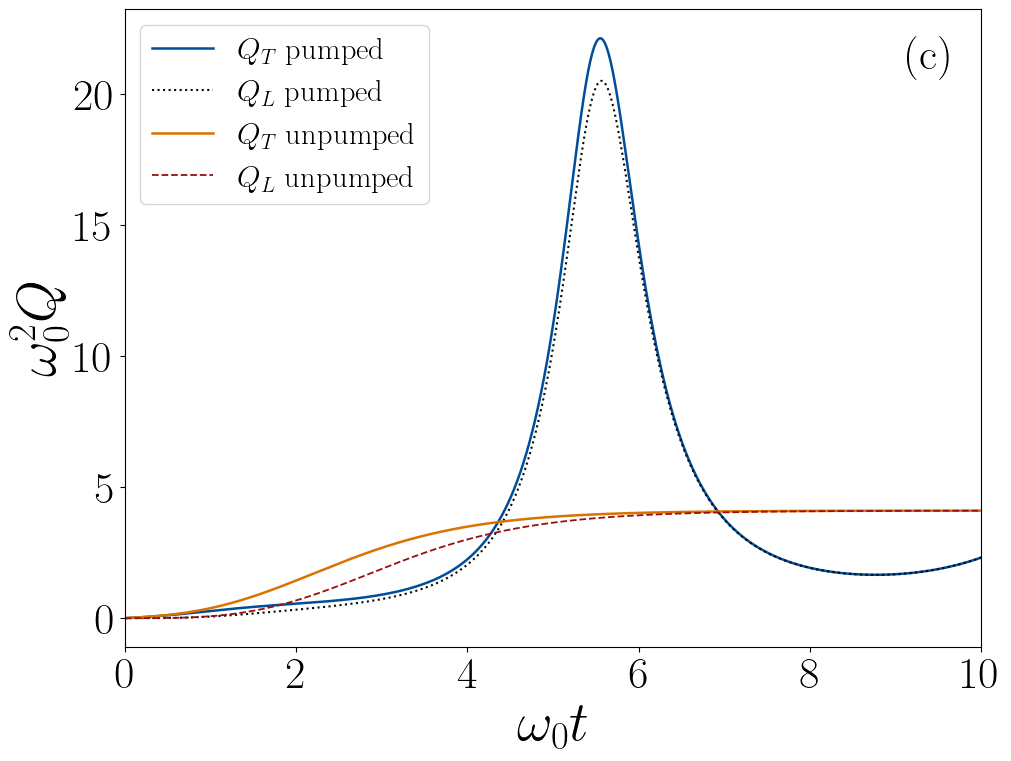}\hfill
    \includegraphics[width=0.46\textwidth,height=0.29\textheight,keepaspectratio]{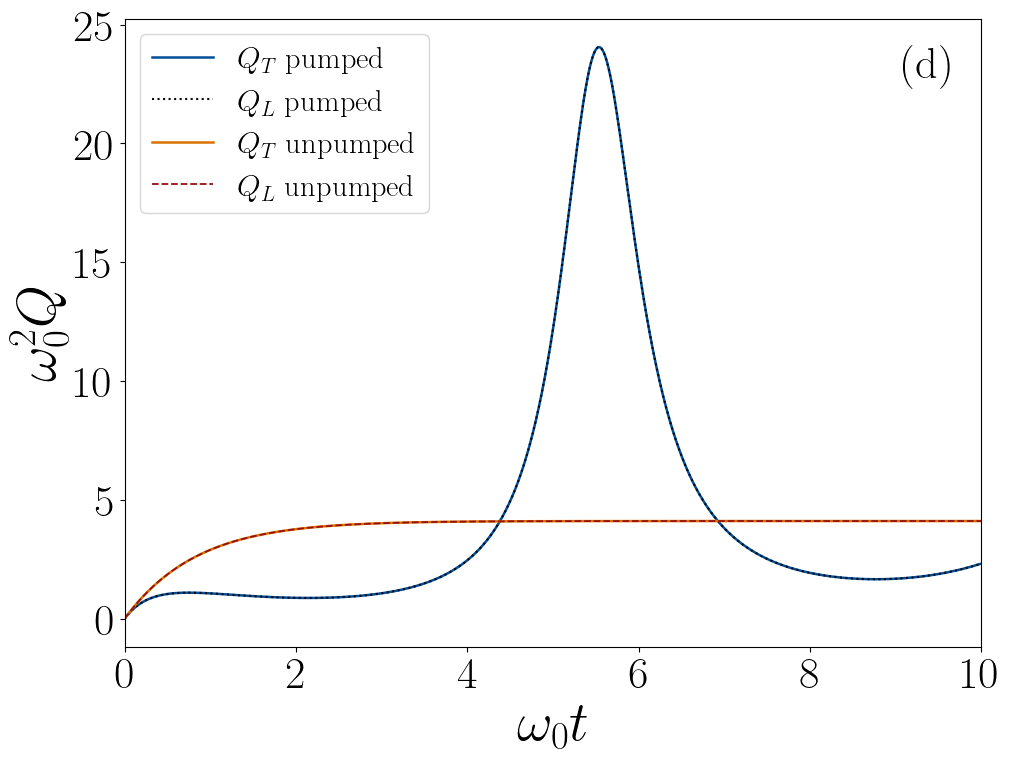}
    \caption{Dimensionless temperature QFI $\omega_0^2Q_T$ and energy-measurement Fisher information $\omega_0^2Q_L$ with and without exponentially correlated stochastic pumping at $T=0.3\omega_0$. Panels (a)--(d) correspond to pure initial states with $\theta_0=0,\pi/4,\pi/2,\pi$, respectively. Parameters: $\Omega/\omega_0=0.91$, $\Delta\omega_0/\omega_0=1$, $\omega_0\tau_c=8.5$, and $\gamma/\omega_0=1$.}
    \label{lowtempexp}
\end{figure*}

At $T=0.3\omega_0$, the occupation is $N(\omega_0)\simeq0.0370$ and the minimum excitation rate for the exponential pump is approximately $-0.01124\gamma$. Figure~\ref{lowtempexp} compares the QFI and energy-measurement Fisher information for four pure initial preparations. The largest QFI among these preparations is obtained for the ground state ($\theta_0=\pi$), with a maximum approximately $5.86$ times that of the unpumped probe (Table~\ref{tab:noise-thermometric-performance}).

At their respective QFI maxima, the pumped and unpumped ground-state preparations have excited-state populations $6.608\times10^{-3}$ and $0.03443$, and dimensionless temperature derivatives $\omega_0\partial_Tp_e\simeq0.3974$ and $0.3695$, respectively. According to Eq.~\eqref{eq:noise-population-qfi}, the enhancement is predominantly due to the reduction of population variances while maintaining substantial temperature sensitivity. Since the initial state is diagonal, the entire enhancement is accessible through energy measurements.

\subsection{Gaussian temporal correlations}
\label{subsec:gaussian-correlations}

The Gaussian pump in Eq.~\eqref{eq:gaussian-correlation} yields a minimum excitation rate of approximately $-0.00936\gamma$ at $T=0.3\omega_0$. Unlike the exponential case, its asymptotic contribution is strongly suppressed, with $\eta_\infty/\omega_0\simeq6.72\times10^{-9}$. From Eq.~\eqref{eq:stationary-population}, the trace distance $D(\rho,\sigma)=\operatorname{Tr}|\rho-\sigma|/2$ between its stationary state and the Gibbs state is approximately $5.8\times10^{-9}$ at this temperature. Thus, the pump can substantially modify the transient dynamics while leaving the stationary state practically unchanged.

\begin{figure*}[t]
    \centering
    \includegraphics[width=0.46\textwidth,height=0.29\textheight,keepaspectratio]{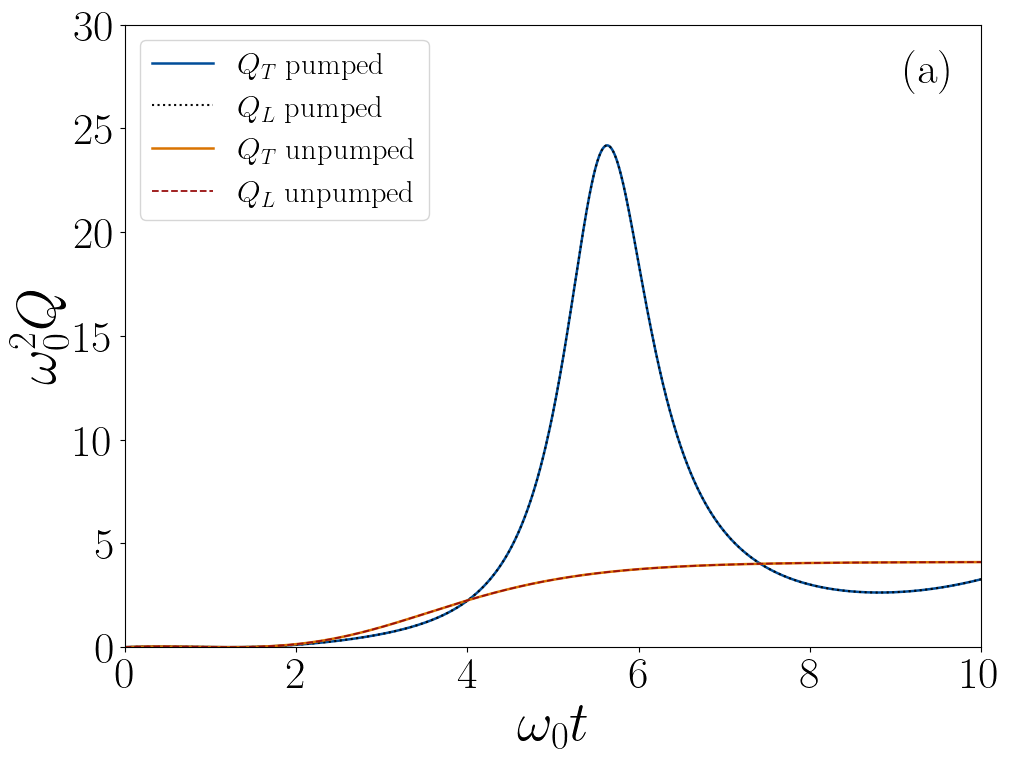}\hfill
    \includegraphics[width=0.46\textwidth,height=0.29\textheight,keepaspectratio]{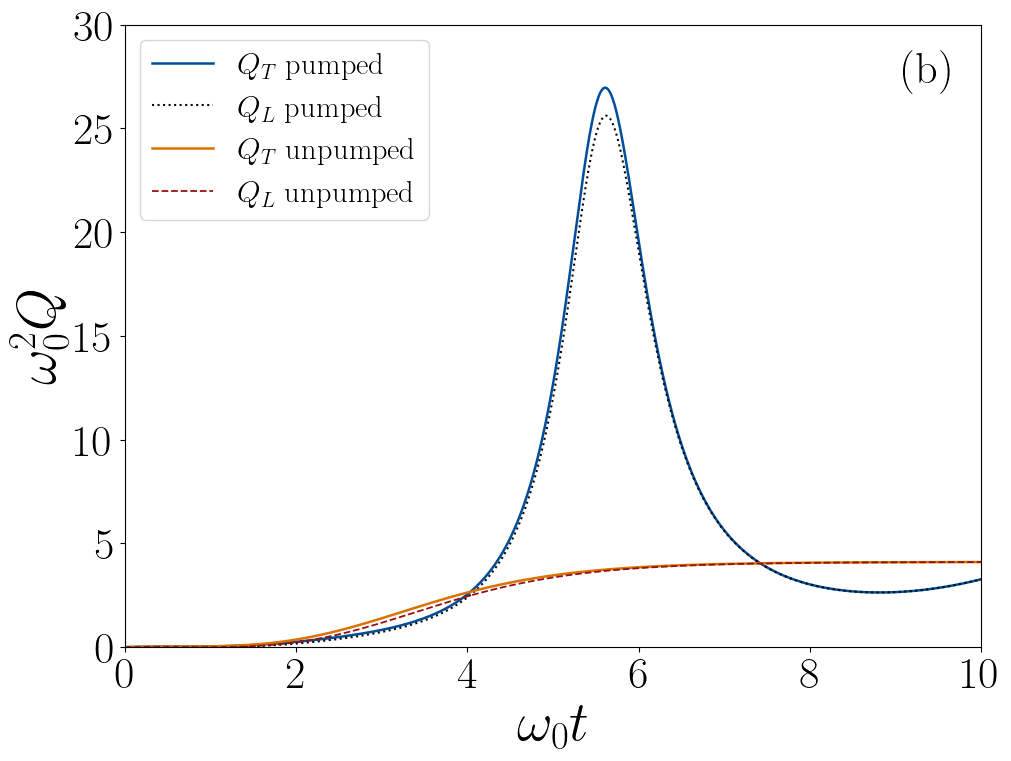}\\[2pt]
    \includegraphics[width=0.46\textwidth,height=0.29\textheight,keepaspectratio]{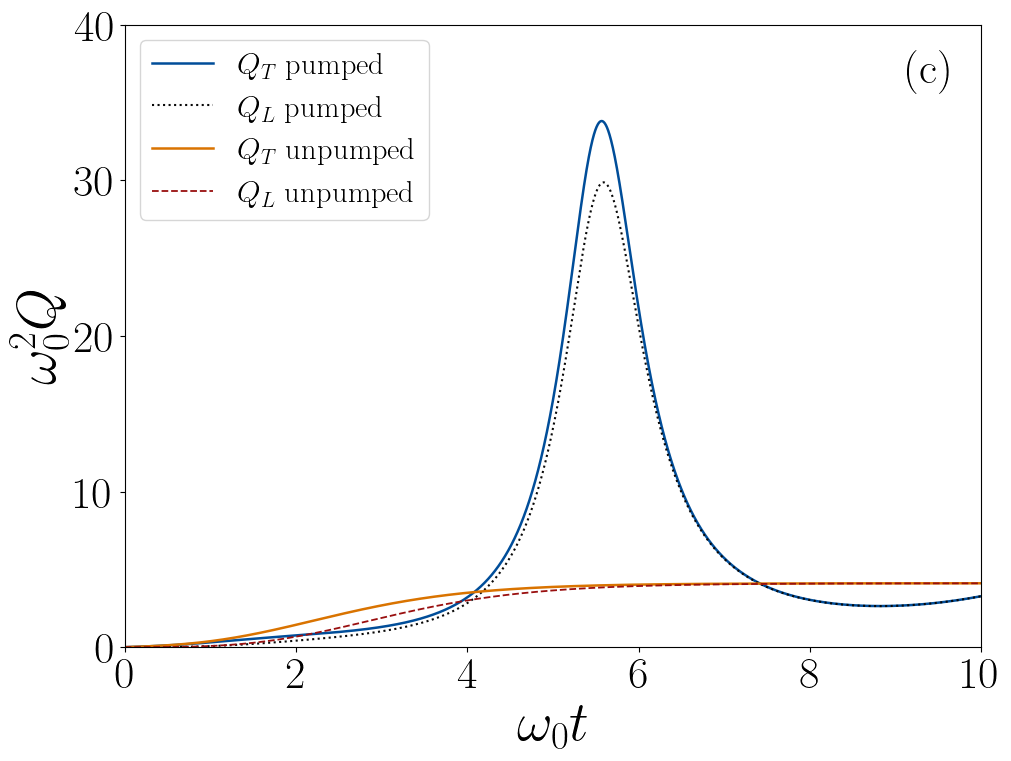}\hfill
    \includegraphics[width=0.46\textwidth,height=0.29\textheight,keepaspectratio]{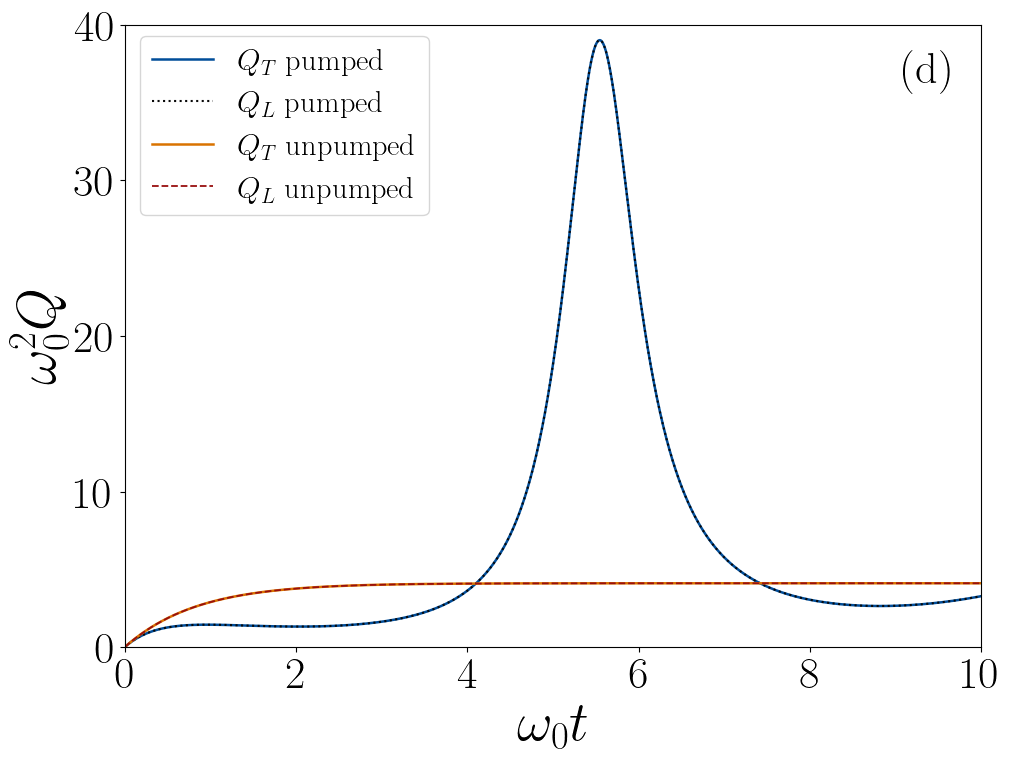}
    \caption{Dimensionless temperature QFI $\omega_0^2Q_T$ and energy-measurement Fisher information $\omega_0^2Q_L$ with and without Gaussian-correlated stochastic pumping at $T=0.3\omega_0$. Panels (a)--(d) correspond to pure initial states with $\theta_0=0,\pi/4,\pi/2,\pi$, respectively. Parameters: $\Omega/\omega_0=0.47$, $\Delta\omega_0/\omega_0=1$, $\omega_0\tau_c=8.5$, and $\gamma/\omega_0=1$.}
    \label{lowtempgauss}
\end{figure*}

As shown in Fig.~\ref{lowtempgauss}, the ground-state preparation again produces the largest QFI among the initial states considered, with a maximum approximately $9.50$ times the unpumped value. At the maximum, $p_e\simeq4.222\times10^{-3}$ and $\omega_0\partial_Tp_e\simeq0.4050$. The temperature derivative is close to that obtained for the exponential pump, but the population variance is smaller, accounting for the larger QFI. The larger enhancement obtained with Gaussian correlations does not imply that they generally yield better thermometric performance, since the two pumps have different integrated noise strengths and have not been optimized under equivalent physical constraints.

\subsection{Temperature dependence and physical limitations}
\label{subsec:noise-temperature-limitations}

\begin{figure}[t]
    \centering
    \includegraphics[width=\columnwidth,height=0.38\textheight,keepaspectratio]{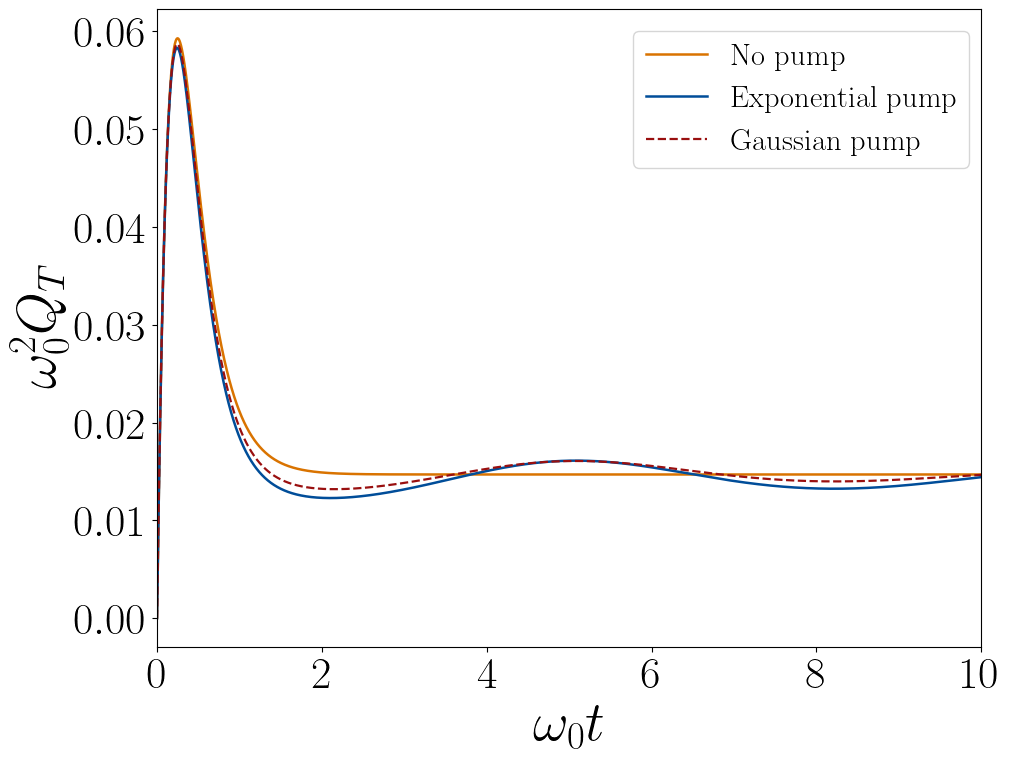}
    \caption{Dimensionless QFI $\omega_0^2Q_T$ at $T=2\omega_0$ for the initial ground state ($\theta_0=\pi$), without pumping and with exponential ($\Omega/\omega_0=0.91$) or Gaussian ($\Omega/\omega_0=0.47$) correlations. Common parameters: $\Delta\omega_0/\omega_0=1$, $\omega_0\tau_c=8.5$, and $\gamma/\omega_0=1$. For all three curves, $Q_T=Q_L$.}
    \label{hightempexp}
\end{figure}

The relative contribution of the pump to the longitudinal relaxation rate, $R(t,T)=2|\eta(t)|/\{\gamma[2N(\omega_0)+1]\}$, decreases with increasing reservoir temperature and scales as $\omega_0|\eta(t)|/(\gamma T)$ for $T\gg\omega_0$ at fixed time and pump parameters. At $T=2\omega_0$, the transition rates remain nonnegative and neither pump enhances the maximum QFI (Fig.~\ref{hightempexp}). Table~\ref{tab:noise-thermometric-performance} summarizes the ground-state results. Although the low-temperature maxima occur at longer interaction times than the high-temperature maxima, both pumps shorten the time required to attain the maximum by approximately $26\%$ relative to the unpumped probe at the same low temperature. A comparison at fixed total experimental time would additionally require accounting for preparation and readout costs.

\begin{table}[t]
    \caption{Maximum dimensionless QFI and corresponding interaction time for the initial ground state over the interval $0\leq\omega_0t\leq10$.}
    \label{tab:noise-thermometric-performance}
    \centering
    \setlength{\tabcolsep}{3pt}
    \begin{ruledtabular}
    \begin{tabular}{clcc}
        $T/\omega_0$ & Protocol & $\omega_0^2Q_{T,\max}$ & $\omega_0t_{\rm opt}$ \\
        \hline
        $0.3$ & Unpumped    & $4.1062$   & $7.446$ \\
        $0.3$ & Exponential & $24.0573$  & $5.536$ \\
        $0.3$ & Gaussian    & $39.0073$  & $5.546$ \\
        \hline
        $2.0$ & Unpumped    & $0.059274$ & $0.250$ \\
        $2.0$ & Exponential & $0.058304$ & $0.244$ \\
        $2.0$ & Gaussian    & $0.058697$ & $0.246$ \\
    \end{tabular}
    \end{ruledtabular}
\end{table}

For the parameter sets investigated, substantial enhancements occur in the CP-indivisible regime. This association does not establish that CP-indivisibility is necessary or sufficient for enhanced thermometric sensitivity. In particular, the large QFI is associated with the small transient population variance, not with negative rates alone.

Numerical evaluation of Eq.~\eqref{eq:noise-cp-condition} over $0\leq\omega_0t\leq10$ gives approximate lower temperature boundaries $T_{\rm crit}^{\rm exp}/\omega_0\simeq0.2828$ and $T_{\rm crit}^{\rm Gauss}/\omega_0\simeq0.2894$ for the adopted parameters. Below the respective boundaries, the effective dynamics can violate complete positivity within this interval. The low-temperature results at $T=0.3\omega_0$ lie within the numerically verified physical domain but are relatively close to its boundary. Small errors in the dynamics can significantly affect the QFI through the small eigenvalues of the probe state. These boundaries concern the effective model, not a fundamental temperature limit of stochastic thermometry.

Finally, complete positivity does not guarantee the quantitative validity of the weak-coupling and Markovian reservoir approximations. In particular, $\gamma/\omega_0=1$ does not establish a separation of dissipative and bare oscillation time scales. The predicted enhancements should therefore be understood as results of the effective model; their microscopic validation requires a controlled hierarchy of time scales. No unbounded enhancement is inferred from approaching the boundary of the physical domain.

For comparison, Fig.~\ref{hightempexp} shows the ground-state results for both correlation functions at $T=2\omega_0$, where the pump has a much smaller effect, as discussed above.

\section{Quantum thermometry under frequency modulation}
\label{sec:frequency_modulation}

In contrast to stochastic pumping, frequency modulation can modify the temperature derivatives of the transition rates themselves and the temperature-dependent phase of the probe coherences. To investigate these effects, we derive the reduced dynamics from the microscopic probe-reservoir interaction, retaining finite-time reservoir correlations.

\subsection{Microscopic model and reduced dynamics}
\label{subsec:fm-microscopic-model}

The total Hamiltonian is $H_{\mathrm{tot}}(t)=H_P(t)+H_E+H_{PE}$, with $H_P(t)$ given by Eq.~\eqref{eq:modulated-hamiltonian},
\begin{equation}
  \begin{aligned}
    H_E&=\sum_k\nu_k b_k^\dagger b_k,\\
    H_{PE}&=\sigma_+B+\sigma_-B^\dagger,\\
    B&=\sum_k g_k b_k.
  \end{aligned}
  \label{fm:interaction}
\end{equation}
Here $b_k$ annihilates a reservoir excitation of frequency $\nu_k$, and $g_k$ is the corresponding coupling. We assume an initially factorized state $\rho_{PE}(0)=\rho(0)\otimes\rho_E(T)$, with $\rho_E(T)=e^{-H_E/T}/Z_E(T)$ and $Z_E(T)=\operatorname{Tr}_E(e^{-H_E/T})$. The spectral density $J(\nu)=\sum_k|g_k|^2\delta(\nu-\nu_k)$ is independent of $T$ and is assumed to be sufficiently regular for the following integrals and their temperature derivatives to exist.

The free probe propagator is $U_P(t)=\exp[-i\Phi(t)\sigma_z/2]$, where $\Phi(t)=\omega_0t+(\chi/\zeta)[1-\cos(\zeta t)]$. In the interaction picture, $\widetilde H_{PE}(t)=e^{i\Phi(t)}\sigma_+B(t)+e^{-i\Phi(t)}\sigma_-B^\dagger(t)$, with $B(t)=\sum_k g_k b_k e^{-i\nu_k t}$. The modulation is thus treated exactly. The two nonvanishing types of reservoir correlation functions are
\begin{align}
    C_\downarrow(u,T)&=\langle B(u)B^\dagger(0)\rangle_T\notag\\ &=\int_0^\infty d\nu\,J(\nu)[N(\nu,T)+1]e^{-i\nu u}, \label{fm:correlation_down}\\
    C_\uparrow(u,T)&=\langle B^\dagger(u)B(0)\rangle_T\notag\\ &=\int_0^\infty d\nu\,J(\nu)N(\nu,T)e^{i\nu u}, \label{fm:correlation_up}
\end{align}
where $N(\nu,T)=(e^{\nu/T}-1)^{-1}$. All first moments and anomalous correlations vanish in the thermal reservoir.

To second order in the probe-reservoir interaction, the time-convolutionless (TCL2) master equation is~\cite{BreuerPetruccione2002}
\begin{equation}
  \begin{aligned}
    \frac{d\widetilde\rho(t)}{dt}={}&-\int_0^t ds\,\operatorname{Tr}_E\\
    &\times[\widetilde H_{PE}(t),[\widetilde H_{PE}(s),\widetilde\rho(t)\otimes\rho_E(T)]].
  \end{aligned}
  \label{fm:tcl}
\end{equation}
Evaluating the double commutator with the thermal correlations gives
\begin{equation}
  \begin{aligned}
    \dot{\widetilde\rho}={}&-i\left[\frac{\delta\omega(t,T)}{2}\sigma_z,\widetilde\rho\right]\\
    &+\gamma_1(t,T)\mathcal D[\sigma_+]\widetilde\rho\\
    &+\gamma_2(t,T)\mathcal D[\sigma_-]\widetilde\rho,
  \end{aligned}
  \label{fm:master}
\end{equation}
with the excitation and relaxation rates
\begin{align}
    \gamma_1(t,T)&=2\int_0^t du\int_0^\infty d\nu\,J(\nu)N(\nu,T)\notag\\ &\quad\times\cos\Theta(t,u,\nu), \label{fm:excitation}\\
    \gamma_2(t,T)&=2\int_0^t du\int_0^\infty d\nu\,J(\nu)[N(\nu,T)+1]\notag\\ &\quad\times\cos\Theta(t,u,\nu), \label{fm:relaxation}
\end{align}
and the Lamb shift (up to a scalar Hamiltonian contribution)
\begin{equation}
  \begin{aligned}
    \delta\omega(t,T)={}&\int_0^t du\int_0^\infty d\nu\,J(\nu)\\
    &\times[2N(\nu,T)+1]\sin\Theta(t,u,\nu),
  \end{aligned}
  \label{fm:shift}
\end{equation}
where $\Theta(t,u,\nu)=\Phi(t)-\Phi(t-u)-\nu u$. No independent pure-dephasing term arises at this order. The upper time limit of the integrals is retained, without averaging over a modulation period. The following dynamics, therefore, corresponds to the truncated TCL2 generator, not the exact microscopic evolution.

Defining $\Gamma(t,T)=\gamma_1(t,T)+\gamma_2(t,T)$ and $A(t)=\gamma_2(t,T)-\gamma_1(t,T)$, we find that $A(t)$ is temperature independent, whereas $\Gamma$ and $\delta\omega$ generally are not. Unlike the stochastic-pumping protocol, both $\Gamma$ and $A$ depend on the external modulation, and the temperature derivatives of $\Gamma$ and $\delta\omega$ also depend explicitly on it. The longitudinal Bloch component satisfies $\dot n_3=-\Gamma n_3-A$, while $n_1+in_2$ satisfies $d(n_1+in_2)/dt=(-\Gamma/2+i\delta\omega)(n_1+in_2)$. With $D_{\mathrm{mod}}(t,T)=\int_0^t ds\,\Gamma(s,T)$ and $\Psi(t,T)=\int_0^t ds\,\delta\omega(s,T)$, the solution for a pure initial state is
\begin{align}
    n_1(t,T)&=e^{-D_{\mathrm{mod}}/2}\sin\theta_0\cos(\phi_0+\Psi), \label{fm:n1}\\
    n_2(t,T)&=e^{-D_{\mathrm{mod}}/2}\sin\theta_0\sin(\phi_0+\Psi), \label{fm:n2}\\
    n_3(t,T)&=e^{-D_{\mathrm{mod}}(t,T)}\cos\theta_0\notag\\ &\quad-\int_0^t ds\,e^{-[D_{\mathrm{mod}}(t,T)-D_{\mathrm{mod}}(s,T)]}A(s). \label{fm:n3}
\end{align}
The transformation back to the Schr\"odinger picture is a temperature-independent rotation about the $z$ axis and leaves the QFI invariant. The Lamb-shift rotation, by contrast, is generally temperature dependent.

For $\chi=0$, we recover the unmodulated microscopic dynamics, with $\Theta(t,u,\nu)=(\omega_0-\nu)u$. In the Markov limit, the transition rates reduce to $\gamma_1=\gamma N(\omega_0,T)$ and $\gamma_2=\gamma[N(\omega_0,T)+1]$, where $\gamma=2\pi J(\omega_0)$. Neglecting the Lamb shift then recovers Eqs.~\eqref{eq:bloch-n1}--\eqref{eq:bloch-n3}. The reference dynamics for the frequency-modulation protocol is defined by setting $\chi=0$ in Eq.~\eqref{fm:master}, retaining the finite-time reservoir correlations and the Lamb shift.

The dynamical map defined by Eqs.~\eqref{fm:n1}-\eqref{fm:n3} has the same affine structure as that of the stochastic-pumping protocol, with $a(t,T)=e^{-D_{\mathrm{mod}}(t,T)}$ and $c(t,T)$ given by Eq.~\eqref{fm:n3} at $\cos\theta_0=0$. The additional unitary rotation does not modify the complete-positivity conditions in Eq.~\eqref{eq:noise-cp-condition}.

\subsection{Temperature sensitivity and the role of coherence}
\label{subsec:fm-temperature-sensitivity}

Let $n_\perp=e^{-D_{\mathrm{mod}}/2}\sin\theta_0$, $z=n_3$, $z_T=\partial_Tz$, $D_T=\partial_TD_{\mathrm{mod}}$, and $\Psi_T=\partial_T\Psi$. The temperature sensitivities are evaluated by differentiating the microscopic coefficients under the integrals, using $\partial_TN(\nu,T)=(\nu/T^2)N(\nu,T)[N(\nu,T)+1]$ and $\partial_TA=0$. In particular, $\dot z_T=-\Gamma z_T-(\partial_T\Gamma)z$, with $z_T(0)=0$, and $D_T$ and $\Psi_T$ are obtained by integrating $\partial_T\Gamma$ and $\partial_T\delta\omega$, respectively, with zero initial conditions. This avoids finite differences in temperature.

Substituting the Bloch-vector solution into Eq.~\eqref{fishtrab}, we obtain, for full-rank density operators,
\begin{equation}
  \begin{aligned}
    Q_T={}&z_T^2+\frac{n_\perp^2D_T^2}{4}+n_\perp^2\Psi_T^2\\
    &+\frac{(zz_T-n_\perp^2D_T/2)^2}{1-n_\perp^2-z^2}.
  \end{aligned}
  \label{fm:qfi_explicit}
\end{equation}
The QFI is independent of the initial azimuthal angle. Within this model, it admits the exact decomposition $Q_T=Q_{\mathrm{diss}}+Q_{\mathrm{phase}}$, where $Q_{\mathrm{phase}}=n_\perp^2\Psi_T^2$ accounts for the temperature information encoded in the Lamb-shift-induced phase, and $Q_{\mathrm{diss}}$ contains the remaining terms. Omitting the Lamb shift would discard precisely the phase contribution, whose relevance depends on its temperature derivative and the interaction time.

From Eq.~\eqref{limfisher}, $Q_L=z_T^2/(1-z^2)$. Combining this with Eq.~\eqref{fm:qfi_explicit} yields, for full-rank states,
\begin{equation}
  \begin{aligned}
    Q_T-Q_L={}&n_\perp^2\Psi_T^2\\
    &+\frac{n_\perp^2[zz_T-(1-z^2)D_T/2]^2}{(1-z^2)(1-n_\perp^2-z^2)}.
  \end{aligned}
  \label{fm:qfi_coherence_contribution}
\end{equation}
The two nonnegative terms distinguish information encoded in the coherence phase from information associated with the joint temperature dependence of the coherence magnitude and populations. However, these additional contributions do not necessarily imply a larger total QFI for coherent initial preparations than for diagonal ones.

\subsection{Numerical results and discussion}
\label{subsec:fm-numerical-results}

\begin{figure*}[t]
    \centering
    \includegraphics[width=0.46\textwidth,height=0.29\textheight,keepaspectratio]{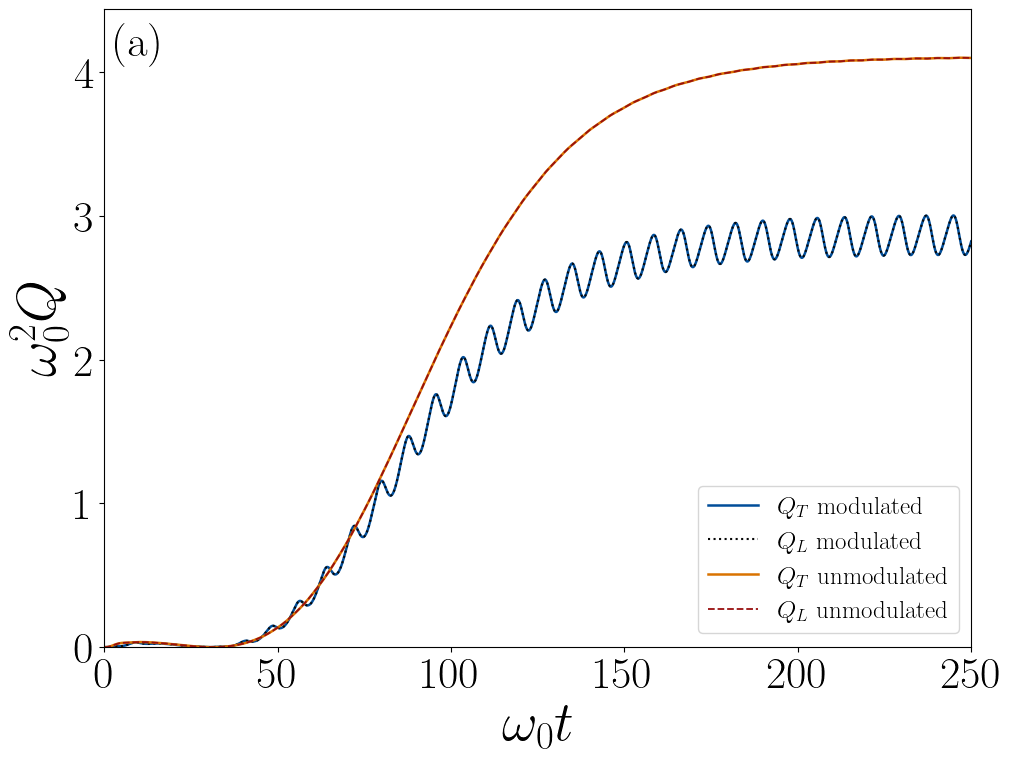}\hfill
    \includegraphics[width=0.46\textwidth,height=0.29\textheight,keepaspectratio]{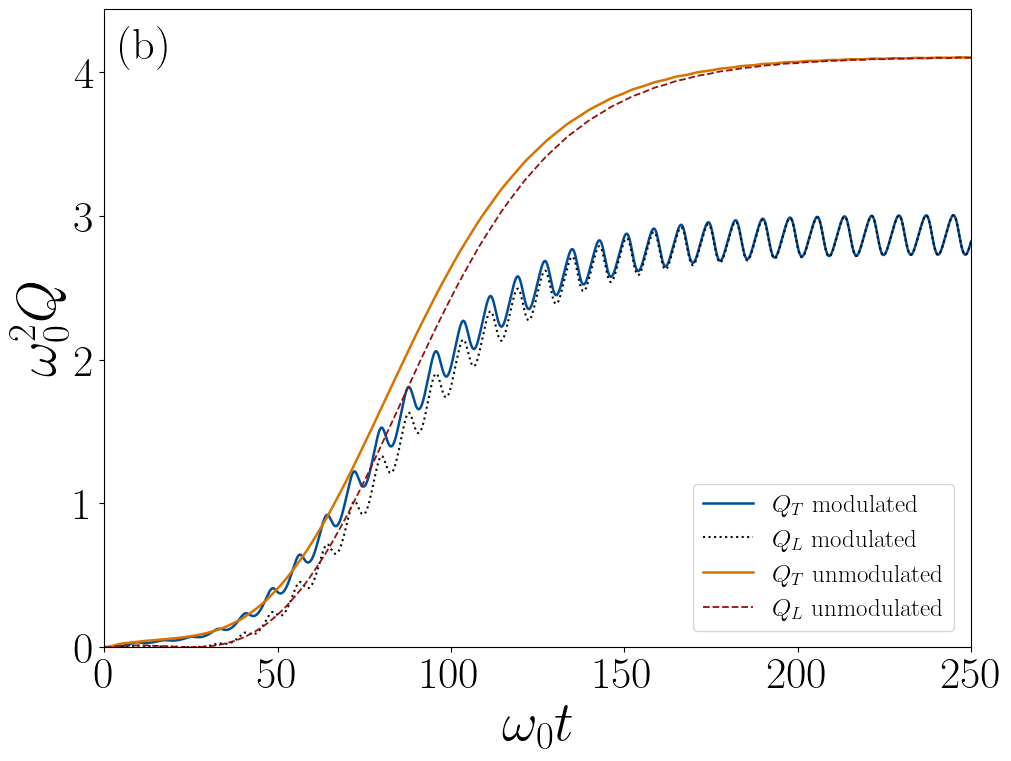}\\[2pt]
    \includegraphics[width=0.46\textwidth,height=0.29\textheight,keepaspectratio]{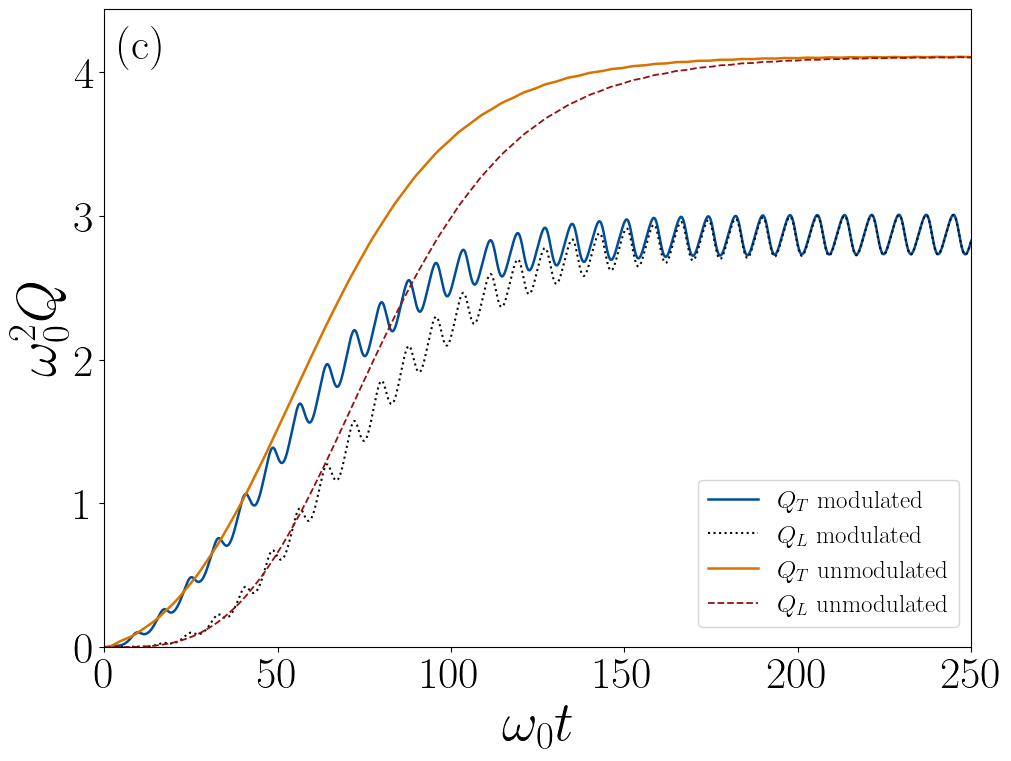}\hfill
    \includegraphics[width=0.46\textwidth,height=0.29\textheight,keepaspectratio]{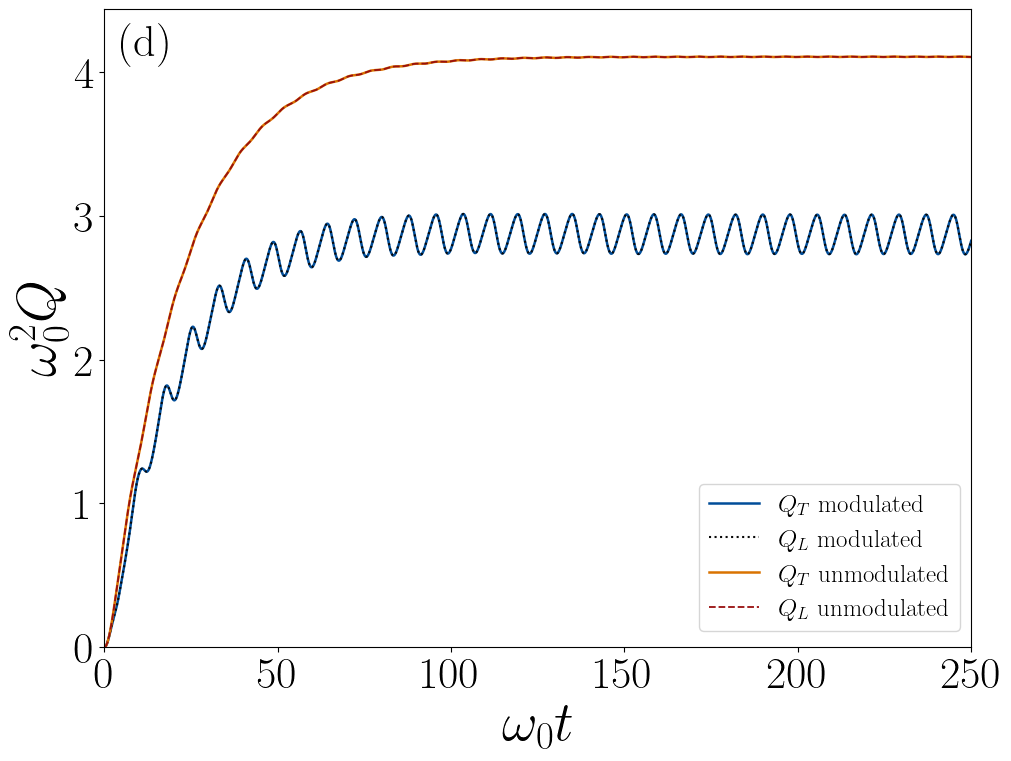}
    \caption{Dimensionless temperature QFI $\omega_0^2Q_T$ and energy-measurement Fisher information $\omega_0^2Q_L$ with and without frequency modulation at $T=0.3\omega_0$. Panels (a)--(d) correspond to pure initial states with $\theta_0=0,\pi/4,\pi/2,\pi$, respectively. The parameters are $\chi/\omega_0=0.6$, $\zeta/\omega_0=0.8$, $\omega_c/\omega_0=3$, and $\gamma/\omega_0=0.04$. The unmodulated dynamics corresponds to $\chi=0$, with all other parameters unchanged.}
    \label{fig:nonstat}
\end{figure*}

We consider an Ohmic spectral density with an exponential cutoff,
\begin{equation}
    J(\nu)=\alpha\nu e^{-\nu/\omega_c},
    \label{fm:ohmic-spectrum}
\end{equation}
where $\alpha$ is a dimensionless coupling parameter and $\omega_c$ is the cutoff frequency. The coupling strength is determined by the unmodulated Markovian decay coefficient $\gamma=2\pi J(\omega_0)$. We set $\gamma/\omega_0=0.04$ and $\omega_c/\omega_0=3$, corresponding to $\alpha\simeq0.00888$. The reservoir temperature is fixed at $T=0.3\omega_0$, while the modulation parameters are $\chi/\omega_0=0.6$ and $\zeta/\omega_0=0.8$.

Figure~\ref{fig:nonstat} compares the thermometric response of the modulated and unmodulated probes for the four initial preparations considered in the preceding section. Unlike classical stochastic pumping, frequency modulation does not enhance the maximum QFI for the chosen parameters. Over the interval $0\leq\omega_0t\leq250$, the maximum dimensionless QFI decreases from approximately $4.1$ to $3.0$ for all four preparations, corresponding to a reduction of about $27\%$.

The modulation also qualitatively changes the long-time thermometric response. While the unmodulated QFI approaches a constant value, the modulated QFI exhibits persistent oscillations with a period corresponding to that of the external modulation. As the initial coherences decay, the curves associated with different initial preparations approach the same periodic response.

For coherent initial preparations, Fig.~\ref{fig:nonstat}(b) and (c), the difference between $Q_T$ and $Q_L$ reveals the contribution of quantum coherence to the transient thermometric sensitivity. The contribution associated with the Lamb-shift-induced phase remains small for the parameters considered, reaching a maximum of $\omega_0^2Q_{\mathrm{phase}}\simeq0.063$ for $\theta_0=\pi/2$. The ground-state preparation reaches the long-time regime considerably faster and requires only energy measurements to attain the QFI.



The complete-positivity conditions in Eq.~\eqref{eq:noise-cp-condition} are satisfied on the numerical time grid for both dynamics, including at nearby reservoir temperatures. Numerical convergence was verified by refining the time and frequency grids.

These results illustrate that external control of the relaxation dynamics does not necessarily enhance thermometric sensitivity. Although frequency modulation modifies both the dissipative dynamics and the temperature-dependent phase of the coherences, neither effect produces an enhancement of the maximum QFI for the parameter set investigated here.

\section{Conclusion}

In this work, we investigated two mechanisms for controlling the thermometric response of a two-level quantum probe coupled to a thermal reservoir: classical stochastic pumping and periodic modulation of the probe transition frequency. Although both controls are independent of the reservoir temperature, they modify the dynamical encoding of temperature information through different physical mechanisms. By comparing the quantum Fisher information with the classical Fisher information associated with energy measurements, we distinguished the temperature information accessible through population measurements from that encoded in quantum coherences.

For classical stochastic pumping, we established analytically that the stationary QFI cannot exceed its Gibbs-state counterpart under the assumptions considered here. Nevertheless, at low temperatures, both exponential and Gaussian temporal correlations can substantially enhance the maximum QFI while reducing the interaction time required to attain it. The Gaussian-correlated field is particularly interesting, as it produces a pronounced transient enhancement while leaving the stationary state practically unchanged. The physical mechanism underlying these enhancements is predominantly the reduction of the population variance while preserving a substantial temperature dependence of the populations. Although the observed enhancements occur in a CP-indivisible regime, our results do not establish non-Markovianity as a necessary or sufficient condition for improved thermometric performance.

For the frequency-modulation protocol, we derived a microscopic time-local master equation retaining finite-time reservoir correlations and the temperature dependence of the Lamb shift. The resulting formulation identifies two distinct contributions to the temperature information encoded in quantum coherences, associated with their magnitude and phase. For the parameters investigated, frequency modulation reduces the maximum QFI and establishes a periodic thermometric response at long times. These results demonstrate that controlling the dissipative and coherent evolution of a quantum probe does not necessarily improve its thermometric sensitivity. Moreover, for both control protocols, energy measurements attain the QFI whenever the initial state is diagonal in the energy eigenbasis.

A natural extension of this work concerns the relationship between non-Markovianity and thermometric sensitivity. A systematic investigation of different temporal correlations and noise strengths could establish under which physical conditions memory effects constitute a resource for temperature estimation. Of particular relevance is the robustness of the transient enhancement against corrections to the effective dynamics, especially near the boundary of complete positivity, where small variations in the probe state can significantly affect the QFI.

Another interesting direction is the optimization of frequency-modulation protocols for reservoirs with different spectral properties. Since frequency modulation modifies the contributions of different reservoir modes to the reduced dynamics, appropriately designed control fields may enhance the temperature sensitivity of both populations and quantum coherences. More generally, the joint optimization of the external control, initial preparation, interaction time, and measurement strategy, under physically equivalent resource constraints, may provide a framework for designing nonequilibrium quantum thermometers.

\begin{acknowledgments}
T.M.M. thanks the São Paulo State Research Foundation (FAPESP) for
Grants No. 2021/01277-2 and No. 2022/09219-4. DOSP acknowledges support from the National Council for Scientific and Technological Development (CNPq) through grant No. 305766/2026-0. LCC acknowledges support from CNPq through grant 308065/2022-0, the National Institute of Science and Technology for Applied Quantum Computing through CNPq grant 408884/2024-0, Goiás State Research Foundation (FAPEG) through grant 202510267001843, and FAPESP through grant 2025/23726-4. L.C.C. thanks the Instituto de Física de São Carlos, Universidade de São Paulo, for its hospitality.
\end{acknowledgments}


\end{document}